\documentclass[conference]{IEEEtran}
\IEEEoverridecommandlockouts
\usepackage[T1]{fontenc}
\usepackage{amsmath,amssymb,amsfonts}
\usepackage{algorithmic}
\usepackage{graphicx}
\usepackage{textcomp}
\usepackage{xcolor}
\usepackage{siunitx}
\def\BibTeX{{\rm B\kern-.05em{\sc i\kern-.025em b}\kern-.08em
    T\kern-.1667em\lower.7ex\hbox{E}\kern-.125emX}}

\input{acro}

\usepackage{csquotes}
\usepackage[backend=biber,style=ieee,doi=false,isbn=false,mincitenames=1,maxnames=2]{biblatex}
\DeclareFieldFormat{sentencecase}{#1} 
\DeclareFieldFormat{titlecase}{#1} 
\usepackage{xpatch}
\xpatchbibmacro{textcite}{\addspace}{\addnbspace}{}{}
\xpatchbibmacro{Textcite}{\addspace}{\addnbspace}{}{}

\DefineBibliographyStrings{english}{
	andothers = et~al\adddot\addspace
}

\usepackage[
  range-phrase=-,
  per-mode=symbol-or-fraction,
  range-units=single,
  list-units=single,
  detect-all,
  list-final-separator={, and },
]{siunitx}

\usepackage{graphicx}
\usepackage{tikz}
\usepackage{subcaption}
\usepackage{pgf-pie}
\usetikzlibrary{positioning, arrows.meta}
 
\usepackage[hidelinks]{hyperref}
\usepackage[capitalise,noabbrev]{cleveref}
\Crefformat{figure}{#2Fig.~#1#3}
\Crefformat{equation}{#2Eq.~(#1)#3}
 
\usepackage{lipsum} 
 
\usepackage{booktabs}

\usepackage[skip=0.33\baselineskip]{caption}

   \renewcommand\arraystretch{1.3}
\usepackage[flushleft]{threeparttable}
\usepackage{multirow}

\defbibfilter{online}{\keyword{online}}
\defbibfilter{normal}{not \keyword{online}}

\usepackage{chemformula}

\usepackage{enumitem}

\begin{document}

\title{Teaching Molecular Communication in Electrical Engineering: Curriculum Design and Lessons Learned}


 \author{\IEEEauthorblockN{%
     Jorge Torres Gómez\IEEEauthorrefmark{1},  \IEEEmembership{Senior~Member, IEEE}, Lisa Y. Debus\IEEEauthorrefmark{1}, \IEEEmembership{Graduate~Student~Member, IEEE},
     Saswati Pal\IEEEauthorrefmark{1}\thanks{This work was supported by the German Federal Ministry of Research, Technology and Space (BMFTR) through the project IoBNT, grant number 16KIS1986K.
     This work was also supported by the German Research Foundation (DFG) through the project NaBoCom, grant number DR 639/21-1, SmartSynch grant number TO 1422/4-1}}%
     \IEEEauthorblockA{\IEEEauthorrefmark{1}%
      School of Electrical Engineering and Computer Science, TU Berlin, Berlin, Germany%
     }%

     \IEEEauthorblockA{jorge.torresgomez@ieee.org, \{l.debus,  saswati.pal\}@tu-berlin.de}
 }

\maketitle
\begin{abstract}
Emerging communication technologies operating over biological substrates are increasingly being researched for applications in precision medicine, environmental monitoring, and industrial biotechnology.
Unlike standard wireless technologies, chemical-based media can be engineered to convey information between distant nodes using molecules as carriers instead of electromagnetic waveforms.
Research in this field challenges communication engineers to complement their background in signal processing, communication theory, and electronics with new fundamentals and constraints of diffusion processes, fluidic mobility, and chemical reaction dynamics.
Despite this growing interdisciplinary relevance, molecular communication remains largely absent from conventional electrical engineering curricula.
In this paper, we introduce a curriculum design for lessons and hands-on sessions to prepare a master's course for students with a background in communication networks.
The course is structured around three fundamental components: the fundamentals of molecular communications, the layered view as a communication protocol, and the use of machine learning methods to address the challenges of \ac{IoBNT} networks.
\end{abstract}


\acresetall

\section{Introduction}
\IEEEPARstart{S}{panning} applications in precision medicine~\cite{bhattacharjee2026exhaled} and industrial scenarios, the \ac{IoBNT} is an active area of research in the electrical engineering community.
The field develops new communication channels that use molecules as information carriers instead of standard electromagnetic waveforms~\cite{xiao2024particle}, tapping into the natural media of biological processes for monitoring and actuation.
Research and innovation in this topic requires an interdisciplinary approach, where the electrical engineering background must incorporate elements of chemistry, physics, and biology.
As such, the field requires new courses that build understanding of \ac{MC} links and help bring researchers and developers into these emerging networks.
This paper introduces a course design, describing its curriculum and providing illustrative examples of lessons and hands-on labs. 

A common medium for sharing information bits in \ac{IoBNT} networks is \ac{MC} links, and their description follows methodologies already used for electromagnetic channels. 
Modeling this physical layer is also abstracted through \ac{LTI} systems, where a \ac{CIR} fully describes amplitude levels at the point of reception.
However, unlike electromagnetic channels, in \ac{MC} links determining the \ac{CIR} requires incorporating the physics of molecular transport, where concepts like diffusion and advection govern propagation, and chemical reactions in the medium can also degrade the signal~\cite{jamali2019channel}.
Other aspects like resource constraints and feasible geometries for engineering transmitters and receivers introduce new elements to incorporate within a course on \ac{MC} topics.

\ac{MC}-related courses are ongoing at universities today, with some common topics and also with different focuses~\cite{jamali2026synthetic,eckford2021molecular,haselmayr2025molcom,fau2026asc,tkn2026course}.
As common topics, principles of chemical reactions and diffusion properties of molecules are part of these courses for the basic understanding of the physical layer of \ac{MC} channels.
With the principles of \ac{MC} channels, modulation schemes are introduced, such as \ac{CSK}, and demodulator schemes, which include estimation and detection algorithms.
More into theoretical aspects, there are lessons related to information theory, aiming not only to analyze engineering \ac{MC} channels but also to understand communication among living cells, as in transduction pathways, see~\cite[Lecture~\num{15}]{eckford2021molecular}, \cite{fau2026asc}.
Other courses include hands-on sessions where students assemble \ac{MC} testbeds using microfluidic circuits where information is carried on the level of salinity~\cite{haselmayr2025molcom}.
Introductory \ac{MC} classes have also been addressed to a general audience in engineering via online videos~\cite{noel2026biophyscomm}.

In this paper, we introduce an elective master's course on \ac{MC} with a larger focus on integrating \ac{AI} into the communication pipeline.
Our main motivation is to provide the fundamentals and technical skills students need to develop \ac{ML}-assisted communication components in \ac{MC} channels.
The specific use of \ac{ML} architectures is due to its alignment with a growing research area in the community, where data-driven solutions are regarded as a way to circumvent the lack of analytic models in realistic channels~\cite{torres-gomez2026communicating}.  

\section{Curriculum design}
\label{sec_experience}

The curriculum is designed as a master's-level course on nanonetworks, with a prerequisite background in either electrical engineering or computer science.
The intended learning outcomes address four capabilities: 1) Describing the constituent elements of \ac{MC} nanonetworks; 2) Applying theoretical knowledge to physical and link layer functions; 3) Examining neural network architectures for \ac{MC}; and 4) Integrating neural network modules within \ac{MC} simulators.

The course combines \num{13} lectures and an equal number of Matlab-based laboratories over one semester, in two sessions per week at $\SI{2}{\hour}$ each, see Table~\ref{tab:curriculum} for a summary.
The content is structured into two major components, with the first covering the fundamentals of molecular communications (\num{5} lectures and labs are devoted), and the second covering the integration of \ac{ML} modules (encompassing \num{7} more lecture and lab sessions each).
For the first component, we motivate engineering \ac{MC} channels in the context of precision medicine and industrial applications, providing various examples from synthetic biology technologies as in \cite{soldner2020survey}.
Next, we introduce the analytical description of diffusion channels, which lets us derive the concept of \ac{CIR}, later used to describe the performance of idealized receivers that mimic the geometry of cells.
From there, we introduce more common topics for communication engineers: modulation, demodulation, detection, and synchronization, mostly focused on point-to-point links.
Accessible literature to prepare for these topics and recommended for student attendees to read is given in \cite{berg1993random,jamali2019channel,nakano2013molecular,kuran2021survey}. 




\begin{table}[t]
\caption{Curriculum sequence and laboratory assignments}
\label{tab:curriculum}
\centering
\footnotesize
\setlength{\tabcolsep}{3pt}
\renewcommand{\arraystretch}{1.12}
\begin{tabular}{
    @{}
    >{\raggedright\arraybackslash}p{0.16\columnwidth}
    >{\raggedright\arraybackslash}p{0.44\columnwidth}
    >{\raggedright\arraybackslash}p{0.32\columnwidth}
    @{}
}
\toprule
\textbf{Units} &
\textbf{Lecture topics} &
\textbf{Related exercises} \\
\midrule

1--4 &
\ac{MC} fundamentals, channel modeling, modulation, link layer and nanonetwork topologies &
1--4: \ac{MC}, channel simulation, modulation, and demodulation\\

5 &
Link-layer functions and synchronization &
5: Synchronization \\

6 &
\ac{AI} fundamentals and channel estimation &
6: \ac{AI}-based distance estimation \\

7--9 &
AI-based synchronization, decoding, and autoencoders &
7--9: \ac{AI}-based synchronization and decoding \\

10--12 &
Explainable \ac{AI}, experimental testbeds, and biological
implementation of \ac{AI} &
12: Explainable \ac{AI} \\

\bottomrule
\end{tabular}
\end{table}

The second component of the course (integration of \ac{ML}) starts by introducing the motivation for including data-driven solutions, which is largely due to a lack of models for realistic \ac{MC} channels.
We illustrate the case in free-diffusion channels, where an obstacle placed between the emitter and the receiver prevents the derivation of closed-form expressions for the \ac{CIR}.
We continue with an overview of reported \ac{ML} architectures and their integration at different layers of \ac{IoBNT} networks.
Next, we devote separate lectures and labs to the individual use of feedforward, recurrent, \ac{RL}, and auto-encoder architectures for the tasks of \ac{CIR} estimation, decoding, synchronization, and modulation, respectively.

The laboratories are designed as coding exercises focused on a fundamental understanding of \ac{MC} and \ac{ML} principles.
The first half of the lab sessions introduces \ac{MC} from a practical point of view.
The students learn to implement simple transmitter, channel, and receiver models and explore the characteristics of \ac{MC} systems in different configurations.
During the laboratories, we discuss problems like nondeterministic latency, inter-symbol interference, and propagation behavior with the students.
In the second half of the lab assignments, we then explore \ac{AI}-based solutions to the discussed problems.
The exercises first introduce very simple \ac{NN} structures to ensure that all students understand how they work.
We then continue with more complex \ac{RL} and \ac{DL} structures in different deployment scenarios.
The final lab lesson reuses the first simple \ac{NN} exercise to introduce explainable \ac{AI} solutions.

\section{Guidelines for Lecture and Lab Sessions in the Synchronization Topic}
\label{sec_lecture_guidelines}

Our \ac{MC} curriculum aims to connect the physical principles of molecular transport with communication models and system design. 
Building on students' prior knowledge of communication networks, the teaching approach combines physical intuition, mathematical representations, and examples that prepare students for the laboratory assignments. 
This section presents guidelines for organizing this progression, using the synchronization lecture as an illustrative example.

\subsection{Lecture Session}

\begin{figure}
    \centering
  \includegraphics[width=\columnwidth]{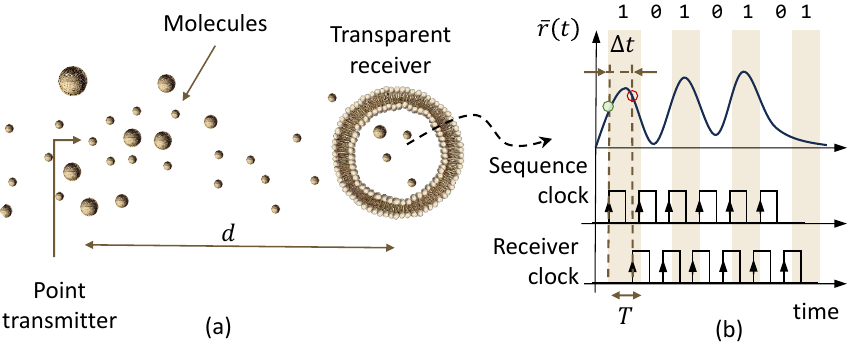}
  \caption{Illustration of the \acf{MC} channel and the clock synchronization problem.}
  \label{fig_synchronization}
\vspace{-1em}
\end{figure}

We devote one lecture to integrating \ac{ML} for synchronization, which is part of the course's second component, as introduced in the section above.
We organize the lecture starting with a recap of the main problem of clock misalignment at the receiver and their dependency with the distance to the emitter.
For that, we introduce the scenario illustrated in \Cref{fig_synchronization}~(a), which consists of a point transmitter and a transparent receiver; this is a scenario already introduced in the first component of the course, for which the \ac{CIR} was already well described.
In this scenario, the receiver's task is to estimate the variable $\Delta t$, as illustrated in (b), where the first conceptual challenge addressed is distinguishing clock mismatch from propagation effects. 
We first contrast an initial clock offset with a mismatch in clock rates, and then consider how changing transmitter--receiver distance affects reception.



\Ac{ML} is introduced after this physical motivation as a means of adapting a receiver parameter when channel conditions change and are unknown. 
The main instructional challenge at this stage is translating a communication objective into an \ac{RL} problem. 
We therefore introduce the environment, observations, actions, policy, and reward successively, relating each concept to its role in receiver adaptation. 
This sequence is intended to connect the abstract learning formulation to the communication problem before introducing a particular algorithm.
We also distinguish the information available to the agent from the physical state of the environment: transmitter--receiver distance can explain channel variation without necessarily being directly available to the receiver.
For this lecture, we refer to the worked formulation in~\cite{debus2023reinforcement,debus2024synchronized,torres-gomez2026communicating,jamali2017symbol}, as basic material.

The next part of the lecture addresses the relationship between individual actions and performance over time. 
We explain this relationship by following consecutive interactions between the receiver and the \ac{RL} agent. 
At each step, the agent receives an observation derived from the received signal and current threshold, selects a threshold adjustment, and obtains a reward from the environment. 
We trace how successive rewards contribute to the discounted return and introduce action values as the expected return from taking a particular action in a given state and following a specified policy thereafter.
This explanation establishes why an action with a favorable immediate reward need not produce the highest return. 
We then introduce a feedforward \ac{NN} as an illustrative action-value approximator~\cite{sutton2018reinforcement}, with receiver observations as inputs and estimated action values as outputs. 
The instructional purpose is to establish the meaning of these inputs and outputs before discussing the network implementation.
The receiver implementations use \ac{PPO} with \ac{LSTM} layers~\cite{debus2023reinforcement,debus2024synchronized}.

The design of the reward function receives particular emphasis because it determines which receiver behavior is reinforced.
The instructor discusses the reward function introduced in \cite{debus2023reinforcement,debus2024synchronized} in detail.
This includes whether the selected reward represents the intended synchronization objective and how a locally favorable decision can affect subsequent reception. 
This prepares the discussion of reward formulations in the laboratory, where alternative choices can be implemented and compared. 

\begin{figure}
    \centering
    \includegraphics[width=0.8\linewidth]{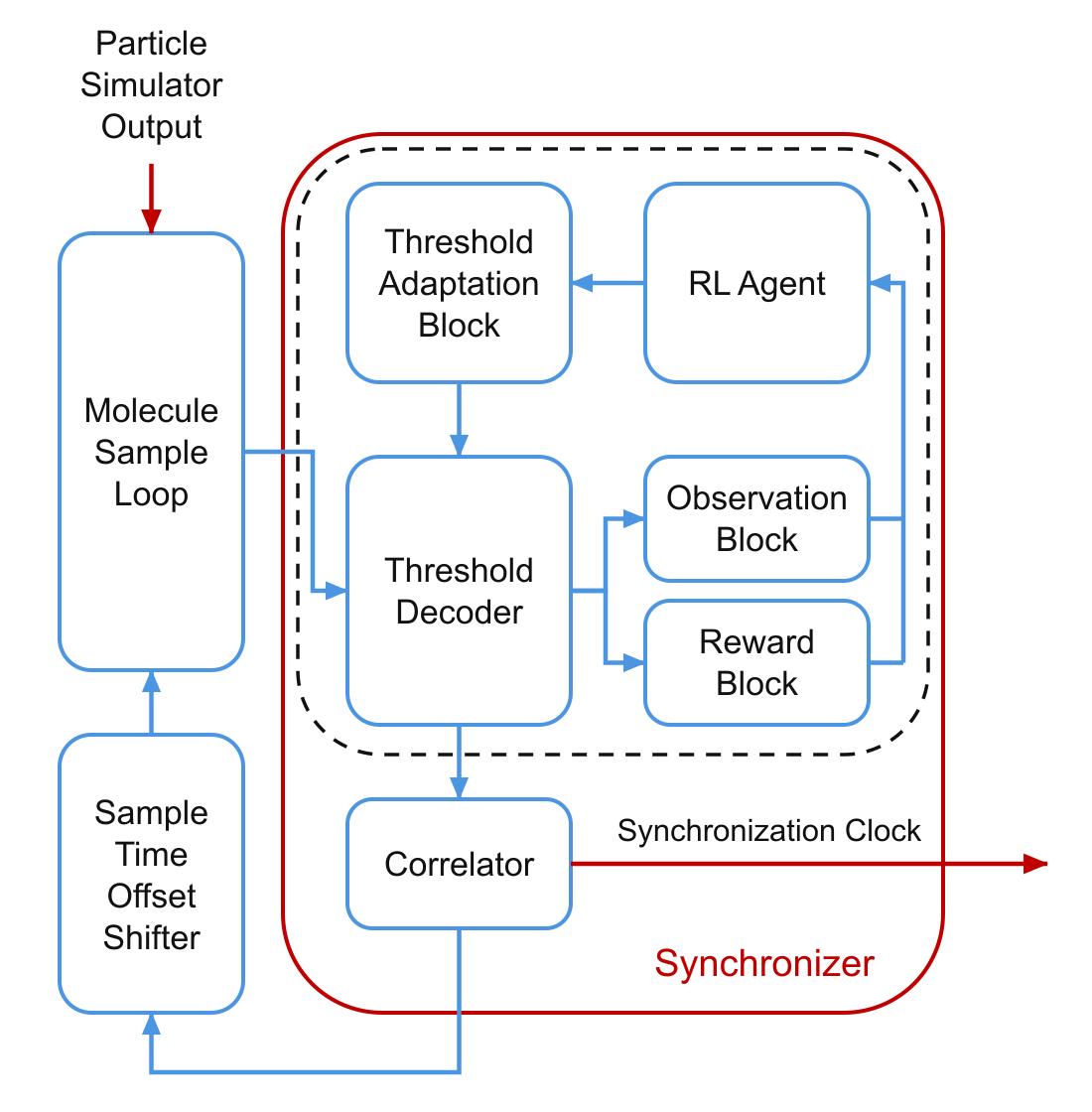}
    \caption{\Ac{RL} architecture for synchronization as shown in ~\cite{torres-gomez2026communicating}.}
    \label{fig_synchronizer_arch}
    \vspace{-2em}
\end{figure}

We then continue with introducing the complete integration of the \ac{RL} components with a correlator decoder, as illustrated in \Cref{fig_synchronizer_arch}.
In this scheme the \ac{RL} module is interfaced with a threshold decoder (which was already introduced in the first component of the course).
The action of the \ac{RL} block is to adjust the threshold level used for the detection of the received pulses and is rewarded in proportion to the total of bits correctly decoded per frame.\footnote{We provide access to code for the system in \Cref{fig_synchronizer_arch} at this link in GitHub \url{https://github.com/tkn-tub/NN_molecular_communications/tree/main/Section_III_B_synchronizer}}
The detector consists of a threshold decoder that feeds a correlator, which evaluates the alignment of the decoded sequence with the stored synchronization frame and adjusts the sampling clock with positive or negative time shifts. 
In this part of the lecture, we emphasize these distinct functions to clarify the specific role of the \ac{RL} modules as integrated to the correlator decoder. 

The next part of the lecture is devoted to introduce the performance metrics true--positive rate, false--positive rate, and symbol time offset. 
These metrics provide complementary views of successful acquisition, false declarations, and timing accuracy.
For that, we use as an example the contribution in~\cite{debus2024synchronized}, which reports true-positive rates of at least $\SI{80}{\percent}$ and false-positive rates below $\SI{5}{\percent}$ for the \ac{RL} synchronizer.
In that evaluation setting, the filter-based reference generally detects slightly more synchronization frames, but produces more false declarations and larger timing offsets for correctly detected synchronization frames.
This comparison provides an instructional example of why receiver performance must be interpreted using several metrics rather than training reward or detection rate alone. 

The lecture closes by connecting these performance criteria to the earlier choices of observations, actions, and rewards. 
Its intended educational outcome is the ability to explain how an \ac{ML} component contributes to synchronization, justify the information and feedback used by that component, and interpret its performance under stated channel conditions. 
These design decisions provide the starting point for the laboratory implementation described next.

\subsection{Laboratory Session}

The lecture on synchronization provides a conceptual bridge between the conventional synchronization exercise and the subsequent AI-based synchronization assignment. The conventional exercise establishes the timing-recovery problem, while the AI-based exercise provides an opportunity to examine \ac{RL}-based adaptation within a receiver architecture.

\begin{figure}
\centering
\includegraphics[width=\columnwidth]{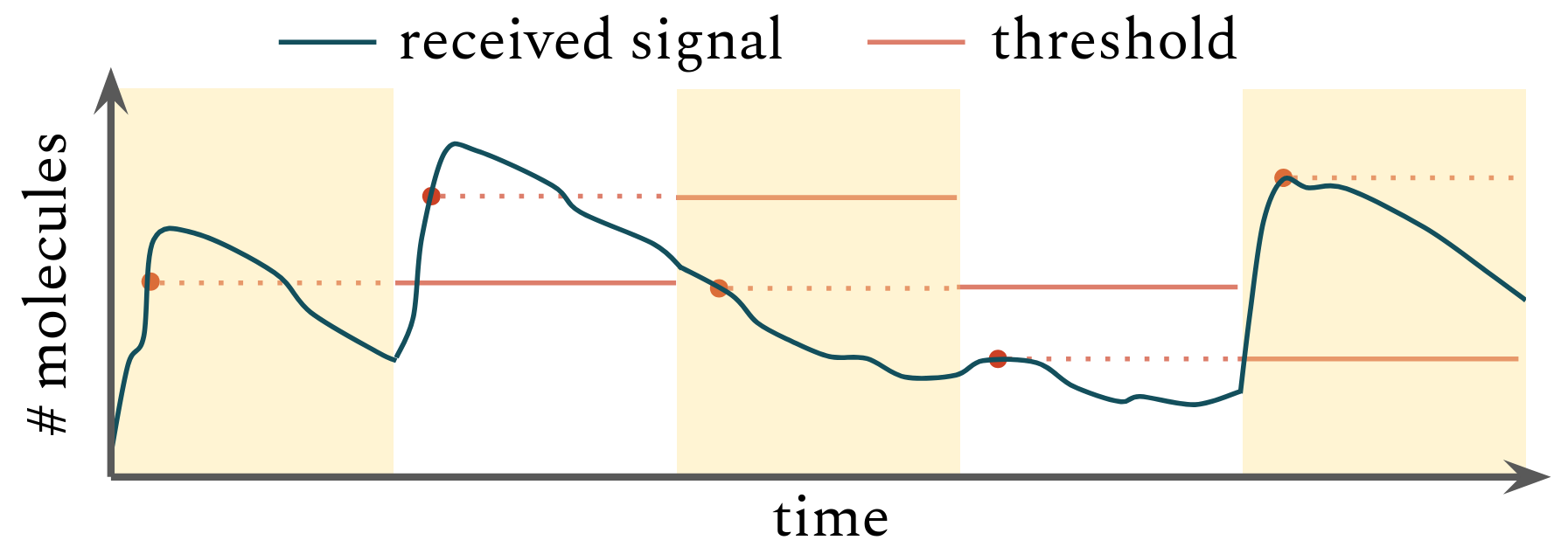} 
\caption{Number of received molecules over the time and the threshold set by the \ac{RL} agent.}
\label{fig_result_th_mols}
\end{figure}

In the exercise, the students implement an \ac{RL}-based synchronizer in Matlab and Simulink, which follows the scheme in \Cref{fig_synchronizer_arch}.
Over the course of the lesson, we develop a working solution based on \cite{debus2024synchronized}.
For their implementation, the students receive real-world testbed data, and, together with the instructor, they analyze the characteristics of the propagation channel and discuss what characteristics the synchronizer must be able to adapt to.\footnote{The testbed data is accessible at \url{https://doi.org/10.21227/ytkm-xp81}}
\Cref{fig_result_th_mols} shows a realization of the receiver sequence, which serves to illustrate the complexity of the task.
The \ac{RL} module should adjust the threshold level from bit to bit adjusting for fluctuating signal levels.

The discussions automatically lead the students to implement their first naive versions of observations, actions, and rewards in the system.
Their fist solutions often focus on using absolute numbers of detected molecules, leaving room for the instructor to discuss time-depended characteristics of the transmission channel.
In the following step, the group then implements given actor, critic, and agent structures together, making sure to talk about why the structures are built the way they are.
Skeleton code in MATLAB and Simulink is provided to the students to allow for focused work on the relevant structures.

Once all parts are implemented, the students are ready to perform their first training runs.
In our experience, their first naive actions, observations, and rewards are likely to learn the synchronization task a little bit but not perform very well.
At this point of the laboratory assignment, students are prompted to come up with and try out alternative rewards.
Different concepts are developed together and active exchange is encouraged.
While the students are generally expected to come up with their own ideas, the instructor also guides the discussions towards viable approaches.
A working solution combines absolute particle numbers with the their development over time.
We have observed that particularly the discussion of how the reward is structured is very helpful for students to understand how an \ac{AI} agent learns and understands its environment.

\section{Discussion and Concluding Remarks}
\label{sec_init_experiences}

Teaching molecular communications to students with a background in electrical engineering or computer science conveys the challenges of interdisciplinary learning.
In our experience, the course is well followed by the students if molecular aspects are contextualized with the communication tasks.
For that, we recommend illustrating the purpose of studying molecular propagation and the process of detecting molecules with various analogies to traditional communication link components.
The field is very rewarding for students, as they learn the general applicability of concepts such as modulation, channel estimation, and reception when molecules are used as information carriers instead of standard electromagnetic waveforms.
Students also become aware of other application domains of communication theory beyond wireless communication.
They are exposed to various use cases in precision medicine or agriculture, where biocompatible networks must be deployed to monitor and actuate biological media. 





\printbibliography[filter={normal},title={References}]


\end{document}